\documentclass[11pt,a4paper]{article}

\usepackage[T1]{fontenc}
\usepackage[utf8]{inputenc}
\usepackage{graphicx}
\usepackage{amsmath,amssymb}
\usepackage{cite}
\usepackage[colorlinks=true,linkcolor=blue,citecolor=blue,urlcolor=blue]{hyperref}
\usepackage{orcidlink}
\usepackage{QCDEX2026}

\newcommand{\pT}{p_\mathrm{T}}
\newcommand{\llpair}{\ell\ell}
\newcommand{\pdfisr}{\textsc{Pythia8-Pdf2Isr}}
\newcommand{\pythia}{\textsc{Pythia8}}
\newcommand{\cascade}{\textsc{Cascade}}
\newcommand{\sqs}{\sqrt{s}}
\newcommand{\as}{\alpha_s}
\newcommand{\kt}{k_\mathrm{T}}
\newcommand{\qs}{q_\mathrm{s}}

\begin{document}

\noindent\includegraphics[width=0.4\textwidth]{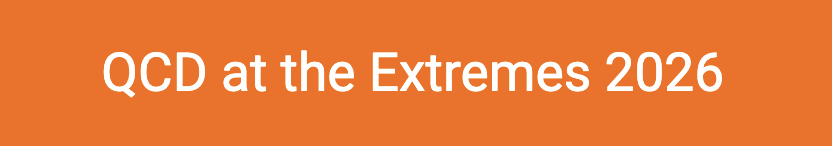}\par
\vspace{0.6em}
\begin{center}
  {\LARGE\bfseries Intrinsic transverse momentum and soft initial-state radiation in low-$\pT$ Drell--Yan production with \pdfisr\par}
  \vspace{0.8em}
  {\large
    D.~Suboti\'c$^{1,*}$\orcidlink{}
    \quad H.~Jung$^{2,3}$\orcidlink{}
    \quad A.~V.~Kotikov$^{4}$\orcidlink{}
    \quad and\quad N.~Rai\v{c}evi\'c$^{1}$\orcidlink{}\par}
  \vspace{0.5em}
  {\small
    $^{1}$Faculty of Science and Mathematics, University of Montenegro, Podgorica, Montenegro\par
    $^{2}$University of Antwerp, Antwerp, Belgium\par
    $^{3}$II.~Institut f\"ur Theoretische Physik, Universit\"at Hamburg, Hamburg, Germany\par
    $^{4}$Bogoliubov Laboratory of Theoretical Physics, Joint Institute for Nuclear Research, Dubna, Russia\par}
  \vspace{0.35em}
  {\small $^{*}$Corresponding author: \href{mailto:dusan.sub@ucg.ac.me}{dusan.sub@ucg.ac.me}\par}
  \vspace{0.35em}
  {\small\itshape refereed by the conveners of QCDEX2026\par}
\end{center}
\vspace{0.5em}

\begin{abstract}
The low transverse-momentum spectrum of Drell--Yan lepton pairs provides a sensitive probe of intrinsic partonic transverse momentum and soft-gluon radiation from the initial state. In this contribution, we investigate their interplay using \pdfisr, which implements the Parton Branching (PB) framework within \pythia\ using consistent evolution ingredients. We discuss the treatment of primordial transverse momentum and introduce a modified recoil prescription that preserves the intrinsic transverse momenta of the hard-scattering initiators. Comparisons with experimental measurements over a wide range of centre-of-mass energies allow us to extract the width of the intrinsic transverse-momentum distribution. Its energy dependence is weaker than in standard \pythia\ but stronger than in PB calculations, with the differences traced to the kinematic reconstruction in the backward-evolution shower. We also examine alternative prescriptions for the strong coupling at low scales and assess their impact on the predicted spectra.
\end{abstract}


\section{Introduction}

The Drell--Yan (DY) process provides one of the cleanest probes of the structure of hadrons, as the leptons in the final state do not interact strongly and can be reconstructed with high precision. At small transverse momentum of the lepton pair, $\pT(\llpair)$, the spectrum is shaped by two effects that lie beyond fixed-order perturbation theory: the intrinsic (primordial) transverse momentum $\kt$ of the incoming partons, and the accumulation of transverse momentum through multiple soft-gluon emissions during the initial-state evolution. Understanding their interplay is essential both for precision measurements at the LHC and for constraining transverse-momentum-dependent (TMD) parton distributions.

In the Parton Branching (PB) method~\cite{Hautmann:2018pb}, TMD parton densities are obtained from solutions of QCD evolution equations in which the transverse momentum of the propagating parton is reconstructed from the momenta of the emitted partons, and the intrinsic-$\kt$ distribution enters as the boundary condition of the forward evolution. The \pdfisr\ approach implements the same evolution conditions in the \pythia\ event generator: the initial-state shower is modified so that it follows the ordering conditions, splitting functions, and kinematic constraints of the underlying parton densities, allowing for a direct comparison between a forward TMD evolution and a backward-evolution parton shower with identical perturbative input~\cite{Jung:2025pdf2isr}.

These proceedings summarise the study published in Ref.~\cite{Subotic:2026paper}.

\section{The \pdfisr\ framework}
\label{sec:framework}

The \pdfisr\ approach~\cite{Jung:2025pdf2isr} modifies the initial-state parton shower of \pythia\ ~\cite{Bierlich:2022pythia} so that it reproduces the effective TMD generated by the DGLAP evolution of the underlying collinear densities. To make the shower consistent with the PB-NLO-2018 densities~\cite{BermudezMartinez:2019pbnlo2018} used in this study, angular ordering is applied, with the transverse momentum of the emitted parton given by $q_T = (1-z)q'$, where $q'$ is the evolution scale and $z$ the longitudinal momentum fraction. Next-to-leading-order (NLO) DGLAP splitting functions are used and the maximum longitudinal momentum fraction is set to $z_M \to 1$. The strong coupling is evaluated at the emission scale $q_T$, so that the infrared region of $\as$ enters both the Sudakov form factor of the evolution and the shower emissions. With these settings, the shower reproduces the PB TMDs, as demonstrated in Ref.~\cite{Jung:2025pdf2isr}.

The DY events are generated at NLO with \textsc{MadGraph5\_aMC@NLO}~\cite{Alwall:2014mg5}, applying Herwig\,6 subtraction terms, since the parton shower follows angular ordering. The procedure of matching NLO matrix elements with the
PB evolution is detailed in Ref.~\cite{Bubanja:2024smallkt}. The collinear PB-NLO-2018 Set2 densities are used throughout, and the corresponding predictions of the PB method are obtained with \cascade~\cite{Baranov:2021cascade}. Because the evolution ingredients (ordering condition, splitting functions, $\as$ scale, and kinematic constraints) are identical on both sides, residual differences between \pdfisr\ and PB predictions can be attributed to the kinematics of the shower rather than to different physics choices.

\section{Recoil treatment of primordial \texorpdfstring{$\kt$}{kT}}
\label{sec:recoil}

In \pythia, the primordial transverse momentum of each hard-scattering initiator is generated from a two-dimensional Gaussian distribution of width $\sigma$, in close analogy to the PB input, where the Gaussian width is related to the root-mean-square intrinsic transverse momentum by $\qs = \sqrt{2}\,\sigma$. In the default \pythia\ treatment, however, a recoil-sharing step enforces exact conservation of the transverse momentum of the beam system by redistributing the net transverse momentum among all beam-related partons, including the hard initiators and the beam remnants. This compensation reduces the effective width observed in the incoming partons or in colour-singlet transverse-momentum spectra: the extracted $\sigma$ deviates from the input value, with a mild $\sqs$ dependence (Fig.~1 of Ref.~\cite{Subotic:2026paper}). While not a problem in itself -- in a general-purpose tune the primordial $\kt$ is an effective parameter fitted to data together with the rest of the underlying-event machinery -- this shift makes the comparison of the intrinsic-$\kt$ width with other approaches indirect.

For comparisons with PB-TMD calculations it is advantageous to preserve a
direct relation between the input non-perturbative distribution and the
extracted transverse momentum. We therefore introduced a modified recoil
prescription in which the intrinsic transverse momentum of the hard
initiating partons is kept as generated, while the full recoil required by
transverse-momentum conservation is absorbed exclusively by the beam
remnants. The setting in \pdfisr\ is
\texttt{BeamRemnants:primordialKTRecoilMode = 1}. Beam-$\pT$ conservation remains exact, and the prescription does not rely on any property specific to Drell--Yan production. With this treatment, the extracted width closely follows the input value. The small residual dependence on $\sqs$ may arise from energy--momentum conservation in the kinematic reconstruction of the event.

\section{Intrinsic \texorpdfstring{$\kt$}{kT} and soft radiation: the energy dependence of \texorpdfstring{$\qs$}{qs}}
\label{sec:qs}

To disentangle the two non-perturbative contributions, we compared \pdfisr\ and PB predictions in three configurations. With only intrinsic $\kt$ providing transverse momentum, neither approach reproduces the characteristic shape and normalisation of the measured spectrum, even at the lowest $\pT$: intrinsic $\kt$ alone provides only a baseline smearing, and the spectrum requires the accumulation of transverse momentum through multiple soft-gluon emissions. With intrinsic $\kt$ switched off and only the evolution active, the two approaches coincide within the theoretical (7-point scale variation) uncertainties; the residual differences are attributed to boost effects, since the transverse momentum is calculated in different reference frames in the backward-evolution shower and in the forward PB evolution. Soft-gluon evolution is therefore common ground, and the remaining differences enter through the non-perturbative boundary. Including both ingredients, a single value of $\qs$ describes the CMS measurement at $\sqs = 13$~TeV in all three invariant-mass bins simultaneously, with the modified recoil prescription visibly improving the low-$\pT$ region relative to the default scheme at the same input width (Fig. 6 of Ref.~\cite{Subotic:2026paper}).

\begin{figure}[t]
  \centering
  \includegraphics[width=0.62\textwidth]{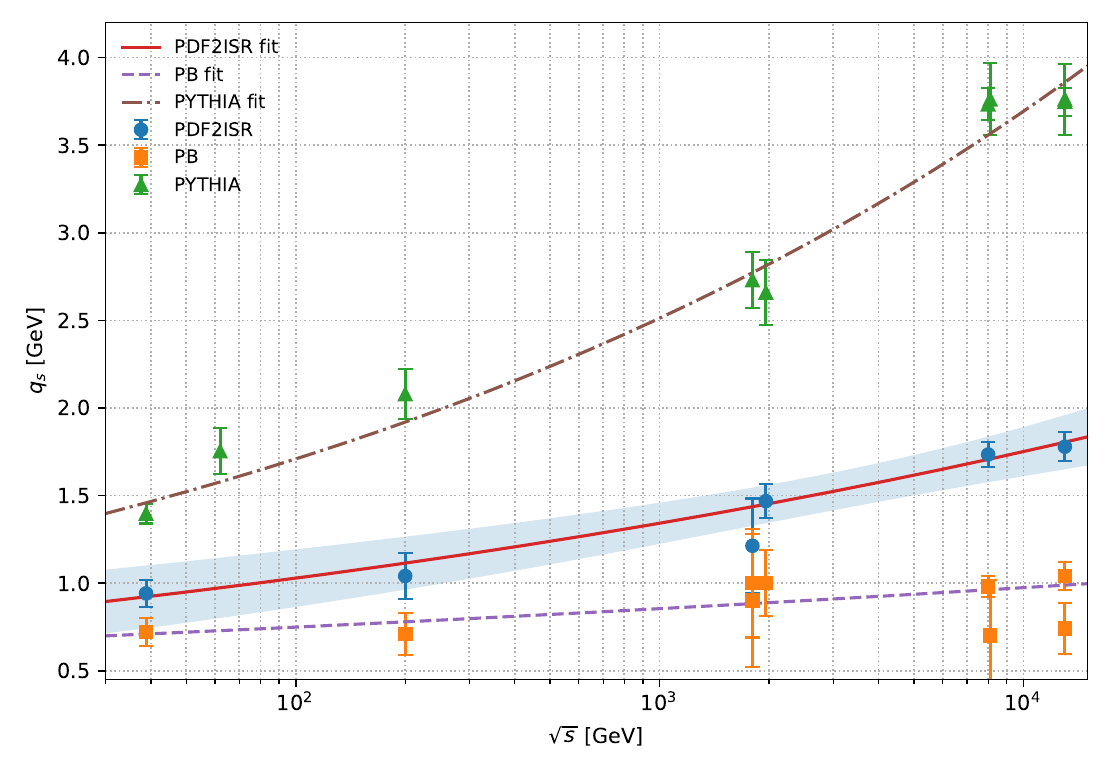}
  \caption{Extracted values of $\qs$ as a function of $\sqs$, with uncertainties defined by $\Delta\chi^2 = 1$. The shaded band corresponds to the 95\% confidence-level interval of the fit. For comparison, the curves obtained from PB~\cite{Bubanja:2025interplay} and from standard \pythia~\cite{CMS:2025scaling} are also shown. Figure taken from Ref.~\cite{Subotic:2026paper}.}
  \label{fig:qs}
\end{figure}

We then determined $\qs$ from fits to DY measurements covering a wide range of centre-of-mass energies, from fixed-target to LHC energies~\cite{E605:1991dy,PHENIX:2019dy,D0:2000dy,CDF:2012dy,ATLAS:2016dy8,CMS:2023dy13}. For the LHC and Tevatron measurements the $Z$-peak region is used, with emphasis on the low-$\pT$ domain, and correlated systematic uncertainties are treated using the full covariance matrices provided in HEPData. The results are displayed in Fig.~\ref{fig:qs} as a function of $\sqs$; all fits yield $\chi^2/\mathrm{n.d.f.}$ between 0.4 and 1.5 (Table 2 of Ref.~\cite{Subotic:2026paper}).

The extracted $\qs(\sqs)$ rises more steeply than the corresponding PB result, but much flatter than the energy dependence obtained from standard \pythia\ tunes~\cite{CMS:2025scaling,Bubanja:2025energy}. This difference is methodological rather than physical. In the forward PB-TMD evolution, the intrinsic-$\kt$ distribution enters as the boundary condition and is carried consistently through the Sudakov evolution. In the backward-evolution shower, the parton ladder is constructed from the hard scale downwards, with boosts and rotations at each step, and the intrinsic $\kt$ is added in a frame reconstructed by that procedure; part of the observed transverse momentum is therefore effectively absorbed into the fitted intrinsic width. The absolute $\qs$ values must accordingly be read within their own framework, while the energy dependence can be compared across frameworks. We also note that similar low-$\pT$ spectra obtained after tuning do not imply identical microscopic dynamics.

\section{The strong coupling in the infrared}
\label{sec:alphas}

Since in PB-NLO-2018 Set2 the coupling is evaluated at the emission scale $q_T$, and soft gluons are followed down to $q_0 = 0.01$~GeV, the low-$\pT(\llpair)$ spectrum is sensitive to the behaviour of $\as$ near and below the Landau pole. We investigated three prescriptions for this region (Fig.~8 of Ref.~\cite{Subotic:2026paper}): (A) hard freezing, the PB-NLO-2018 default, in which $\as$ is frozen below a cutoff $q_\mathrm{min} = 1$~GeV; (B) a fixed gluon mass, giving a smooth transition motivated by dynamical mass generation~\cite{Cornwall:1982}; and (C) a scale-dependent running gluon mass~\cite{Aguilar:2014}, with parameters tuned to reproduce option~A.

\begin{figure}[t]
  \centering
  \begin{minipage}{0.32\textwidth}
    \centering
    \includegraphics[width=\textwidth]{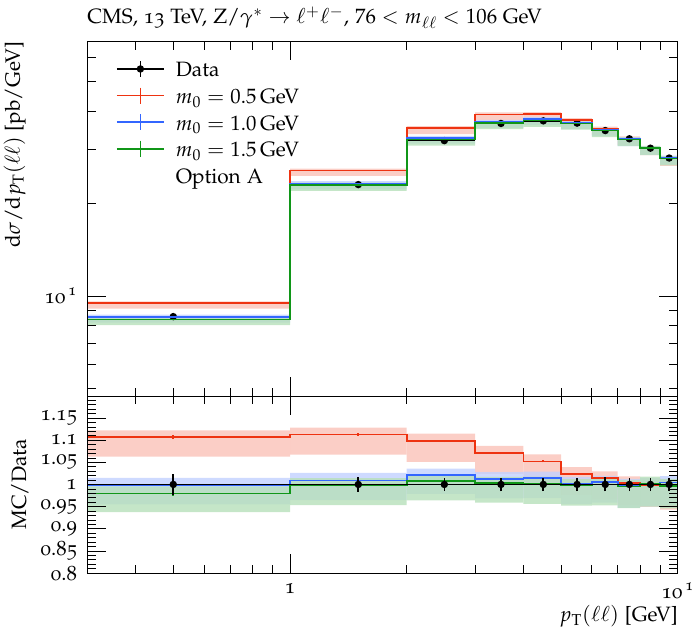}
  \end{minipage}\hfill
  \begin{minipage}{0.32\textwidth}
    \centering
    \includegraphics[width=\textwidth]{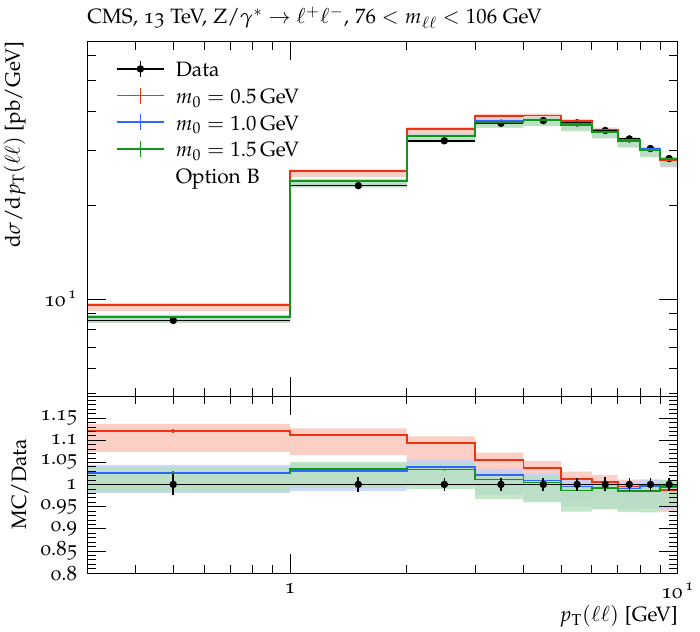}
  \end{minipage}\hfill
  \begin{minipage}{0.32\textwidth}
    \centering
    \includegraphics[width=\textwidth]{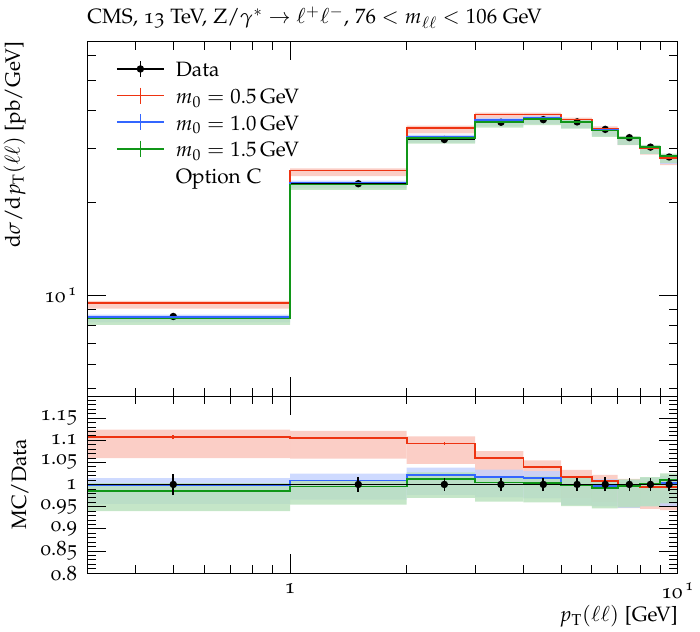}
  \end{minipage}
  \caption{Transverse-momentum distributions of DY lepton pairs in the $Z$-peak region at $\sqs = 13$~TeV, obtained with the \pdfisr\ approach using the three infrared treatments of $\as$ -- hard freezing (left), fixed gluon mass (middle), running gluon mass (right) -- for the illustrative scale values $q_\mathrm{min} = m_0 = 0.5$, $1.0$, and $1.5$~GeV, compared with the CMS measurement. The uncertainty bands show the 7-point theoretical uncertainties. Figure taken from Ref.~\cite{Subotic:2026paper}.}
  \label{fig:sens13}
\end{figure}

At $\sqs = 13$~TeV the three prescriptions separate visibly in the first few GeV of the spectrum, as shown in Fig.~\ref{fig:sens13}. Smaller values of the infrared scale (e.g.\ $q_\mathrm{min} = m_0 = 0.5$~GeV) lead to a larger low-scale coupling, which enhances soft initial-state radiation and produces a visible excess in the lowest-$\pT$ bins, observed consistently in all three prescriptions. The $1.0$ and $1.5$~GeV choices give similar spectra, indicating that once the infrared coupling is sufficiently moderated, the spectrum is only weakly affected by further changes of the scale. Concerning the functional form, the fixed-gluon-mass prescription exhibits the largest deviation from the measurements relative to the hard-freezing and running-gluon-mass prescriptions; this deviation remains covered by the 7-point scale-variation band but is larger than the experimental uncertainty in the low-$\pT$ region. At the lower energies, $38.8$~GeV to $1.96$~TeV, the three prescriptions overlap within the experimental uncertainties (Fig. 10 from Ref.~\cite{Subotic:2026paper}), and the data cannot discriminate between them. The discriminating power thus grows with $\sqs$: the higher the energy, the larger the role of accumulated soft-gluon radiation, and the infrared region of $\as$ is probed most effectively in the $Z$-peak low-$\pT$ region at TeV-scale energies.

\section{Summary}
\label{sec:summary}

We have studied non-perturbative effects and soft-gluon dynamics in low-$\pT$ Drell--Yan production using the \pdfisr\ framework, in which the \pythia\ initial-state shower follows the same evolution ingredients as the PB-TMD densities. A modified recoil prescription, in which the compensating transverse momentum is absorbed exclusively by the beam remnants, preserves the input width of the intrinsic-$\kt$ distribution and enables a direct comparison of the non-perturbative input between the backward-evolution shower and forward TMD evolution. Neither intrinsic $\kt$ nor soft-gluon evolution alone describes the measured spectra; with both included, a single $\qs$ per energy describes the data from $38.8$~GeV to $13$~TeV. The extracted $\qs(\sqs)$ rises more steeply than in PB and much flatter than in standard \pythia, a difference traced to the kinematic reconstruction of the backward-evolution shower. Finally, the low-$\pT$ spectrum at the highest energy is sensitive to the infrared treatment of $\as$, while at lower energies the prescriptions cannot be distinguished within current uncertainties.

\section*{Acknowledgements}
We thank the organisers of the QCD at the Extremes 2026 workshop for the opportunity to present this work. This work is part of a national scientific project funded by the Montenegrin Ministry of Education, Science and Innovation, and was supported by the networking activities of COST Action CA24159 (SHARP).

\bibliographystyle{QCDEX2026}
\bibliography{QCDEX2026}

\end{document}